\ifx\pdfoutput\undefined\else\pdfoutput=1\fi
\documentclass[11pt,a4paper]{article}

\usepackage{iftex}
\ifLuaTeX
  \usepackage{fontspec}
  \usepackage{babel}
  \babelprovide[import, main]{english}
\else
  \usepackage[T1]{fontenc}
  \usepackage[utf8]{inputenc}
  \usepackage{lmodern}
\fi

\usepackage[margin=24mm]{geometry}
\usepackage{amsmath,amssymb,amsthm,mathtools}
\usepackage{booktabs,tabularx,array,xcolor,microtype}
\PassOptionsToPackage{hyphens}{url}
\usepackage[unicode,colorlinks=true,linkcolor=blue!40!black,citecolor=blue!40!black,urlcolor=blue!40!black]{hyperref}
\hypersetup{
  pdftitle={A Linear Separation Between Classical and Adversarial Half-Duplex Communication Complexity for Total Boolean Predicates},
  pdfauthor={Timur Kuptsov}
}

\allowdisplaybreaks

\newtheorem{theorem}{Theorem}[section]
\newtheorem{lemma}[theorem]{Lemma}
\newtheorem{proposition}[theorem]{Proposition}

\theoremstyle{definition}
\newtheorem{definition}[theorem]{Definition}
\newtheorem{construction}[theorem]{Construction}
\newtheorem{remark}[theorem]{Remark}

\newcommand{\R}{\mathbb{R}}

\newcommand{\E}{\mathbb{E}}
\newcommand{\CC}{\mathrm{CC}}
\newcommand{\CCloc}{\mathrm{CC}_{\mathrm{loc}}}
\newcommand{\CCND}{\mathrm{CC}^{\mathrm{ND}}}
\newcommand{\CConeND}{\mathrm{CC}_1^{\mathrm{ND}}}
\newcommand{\Rzero}{R_0^{\mathrm{pub}}}
\newcommand{\Ca}{C_{\mathrm{a}}^{\mathrm{hd}}}
\newcommand{\Caloc}{C_{\mathrm{a},\mathrm{loc}}^{\mathrm{hd}}}
\newcommand{\Cov}{\mathrm{Cov}_{\mathrm{frac}}}
\newcommand{\Covone}{\mathrm{Cov}_{\mathrm{frac}, 1}}
\newcommand{\Covzero}{\mathrm{Cov}_{\mathrm{frac}, 0}}
\newcommand{\Ccov}{C^{\mathrm{cov}}}
\newcommand{\Lprot}{L_{\mathrm{prot}}}
\newcommand{\indep}{\mathrm{indep}}
\newcommand{\proj}{\mathrm{proj}}
\newcommand{\actr}{\mathsf{r}}
\newcommand{\acts}{\mathsf{s}}
\newcommand{\AND}{\mathsf{AND}}
\newcommand{\EQ}{\mathsf{EQ}}
\newcommand{\1}{\mathbf{1}}

\title{A Linear Separation Between Classical\\
and Adversarial Half-Duplex Communication Complexity\\
for Total Boolean Predicates}

\author{Timur Kuptsov\\\small Faculty of Mechanics and Mathematics, M.~V.~Lomonosov Moscow State University\\\small\texttt{timur.kuptcov@math.msu.ru}}

\date{December 2026}

\begin{document}
\maketitle

\begin{abstract}
Vereshchagin and Dektiarev (\emph{Sb.\ Math.} \textbf{216}:6 (2025), 742--779; \texttt{arXiv:2405.16881}) refuted the conjecture that adversarial half-duplex communication complexity $\Ca(f)$ equals classical communication complexity $\CC(f)$ on all total functions ($5$ vs.\ $6$ on a $13$-valued function), and asked whether $\Ca(f) < \CC(f)$ holds for a total Boolean predicate, whether the gap on total functions over a fixed alphabet can grow unboundedly, and whether partial functions admit a super-logarithmic gap in the local model. We resolve all three questions simultaneously in strong $\Omega(n)$ linear form via an explicit family of total Boolean predicates $F_n \colon \{0, 1\}^n \times \{0, 1\}^n \to \{0, 1\}$. We first construct a $4$-round protocol for a Boolean predicate $B_{16\times 14}$ with $\Ca(B_{16\times 14}) = 4 < 5 = \CC(B_{16\times 14})$ and fractional monochromatic covering number $\Cov(B_{16\times 14}) = 9 + 8 = 17 > 2^4$. A dual-polarity Kronecker lifting $F_5 = \overline{B} \oplus B$ and $F_{5m} = F_5^{\otimes m}$ ($m = \lfloor n/5\rfloor$) then gives $\Ca(F_n) \le \frac{4}{5}\,n + 2$, while $\CC(F_n) \ge \CConeND(F_n) \ge \lceil m \log_2 17 \rceil$ and $\Rzero(F_n) \ge m \log_2 17$, establishing an $\Omega(n)$ separation even against one-sided non-deterministic and Las Vegas classical protocols.
\end{abstract}

\section{Introduction}\label{sec:intro}

In Yao's classical two-party communication model~\cite{Yao79,KN97}, Alice receives $x \in \mathcal{X}$, Bob receives $y \in \mathcal{Y}$, and the players compute a function $f \colon \mathcal{X} \times \mathcal{Y} \to \mathcal{Z}$ by exchanging bits one per round according to a fixed protocol tree: in every round, a predetermined player speaks while the other listens. Motivated by Karchmer--Wigderson games~\cite{KW88} for multiplexer relations and approaches to the Karchmer--Raz--Wigderson (KRW) conjecture~\cite{KRW95,Meir20}, Hoover, Impagliazzo, Mihajlin, and Smal~\cite{HIMS18} generalized Yao's model to communication over a \emph{half-duplex} (``walkie-talkie'') channel. In each synchronized round of a half-duplex protocol, Alice and Bob independently choose one of three actions: $\mathrm{send}(0)$, $\mathrm{send}(1)$, or $\mathrm{receive}$.
\begin{itemize}
  \item If one player sends $b \in \{0, 1\}$ and the other chooses $\mathrm{receive}$, the round is \emph{normal} (classical) and the receiver observes $b$.
  \item If both players send simultaneously, the round is \emph{spent} (wasted): both bits are lost, and neither sender learns the other's action.
  \item If both players choose $\mathrm{receive}$ simultaneously, the round is \emph{silent}.
\end{itemize}
In the \emph{half-duplex model with (malicious) adversary}~\cite{HIMS18,DV25}---the weakest and most demanding of the three half-duplex models---whenever a silent round occurs, a malicious adversary delivers an arbitrary bit $j \in \{0, 1\}$ to Alice and an arbitrary, possibly different bit $i \in \{0, 1\}$ to Bob. A protocol computes a total function $f$ if for every $(x, y) \in \mathcal{X} \times \mathcal{Y}$ and every sequence of adversarial choices in silent rounds, both players halt simultaneously at leaves carrying the same label $f(x, y)$. Denoting the classical deterministic communication complexity of $f$ by $\CC(f)$ and its adversarial half-duplex complexity by $\Ca(f)$, one always has $\frac{1}{2}\CC(f) \le \Ca(f) \le \CC(f)$~\cite{HIMS18}.

For several years it remained open whether $\Ca(f)$ can ever be strictly smaller than $\CC(f)$ for a total function; equality was conjectured in~\cite[p.~67]{SmalThesis}. On partial functions, Vereshchagin and Dektiarev~\cite[Theorem~1]{DV25} exhibited a natural partial function $g_n$ on $\{0, 1, \actr\}^n \times \{0, 1, \actr\}^n$ with $\Ca(g_n) \le n$ and $\CC(g_n) \ge 2n$, but showed~\cite[Theorem~2]{DV25} that in the \emph{local} output model (where leaves output functions $(p(x), q(y))$ agreeing on $\mathrm{dom}(f)$ rather than constants) this $2$-factor separation collapses to a logarithmic gap $\CCloc(g_n) = n + \log_2 n \pm O(1)$. Crucially, for \emph{total} functions, local and global complexities are identical in both classical and adversarial half-duplex models~\cite[Lemmas~2 and~3]{DV25}. Vereshchagin and Dektiarev~\cite[Theorems~5 and~6]{DV25} then disproved $\Ca = \CC$ on total functions by constructing a $5$-round protocol computing a total $13$-valued function $M$ on a $29 \times 15$ domain with $\Ca(M) \le 5$ and $\CC(M) = 6$, and posed all three remaining questions in~\cite[Section~6]{DV25}:
\begin{enumerate}
  \item[\textbf{(Q1)}] \emph{Is there a partial function $f$ on words of length $n$ over a fixed alphabet with a super-logarithmic gap between the local half-duplex and the local classical complexities?}
  \item[\textbf{(Q2)}] \emph{Is there a total function with values in $\{0, 1\}$ (a total Boolean predicate) for which $\Ca(f) < \CC(f)$---and can $\CC(f) - \Ca(f)$ be unbounded or linear on total Boolean predicates?}
  \item[\textbf{(Q3)}] \emph{Is there a total function $f_n$ on words of length $n$ over a fixed alphabet with a super-constant gap $\CC(f_n) - \Ca(f_n) \to \infty$ as $n \to \infty$?}
\end{enumerate}
At the same time, recent rank lower bounds have established exact equality $\Ca(f) = \CC(f) = n + 1$ for all standard full-rank Boolean predicates: first for $\EQ_n$, $\mathrm{DISJ}_n$, and $\mathrm{GT}_n$ via triangular fooling sequences and rank-$2$ compatibility matrices~\cite{Kup26} and independently via ordered fooling sets~\cite{Dek26}, and subsequently for $\mathrm{IP}_n$ via the universal real partition-rank bound $\sum_{z \in \mathcal{Z}} \operatorname{rank}_{\R} I_z(f) \le 2^{\Ca(f)}$~\cite{KupIPmal}. Consequently, any construction breaking $\Cov(f) > 2^{\Ca(f)}$ must necessarily satisfy $\sum_{z \in \mathcal{Z}} \operatorname{rank}_{\R} I_z(f) \le 2^{\Ca(f)} < \Cov(f)$---a strict separation between real partition rank and fractional monochromatic covering number.

\paragraph{The fractional covering barrier.}
Regarding~(Q3), Vereshchagin and Dektiarev suggested investigating the direct powers $M^{\times n}$ of their $5$-round function, noting that they saw no technique to lower-bound $\CC(M^{\times n})$. Indeed, for any total function $f \colon \mathcal{X} \times \mathcal{Y} \to \mathcal{Z}$, its \emph{fractional monochromatic covering number} $\Cov(f) := \sum_{z \in \mathcal{Z}} \Covone(I_z(f))$ satisfies $\Cov(f^{\times n}) = \Cov(f)^n$, while by Lov\'asz--Stein rounding~\cite{Lov75} its integral covering number satisfies $\Ccov(f^{\times n}) \le (1 + n \ln(|\mathcal{X}|\cdot|\mathcal{Y}|))\,\Cov(f)^n$ (Proposition~\ref{prop:lovasz-stein-barrier}). Because the function $M$ of~\cite{DV25} admits a monochromatic partition of size $C^D(M) = 30 < 32 = 2^5$, its non-deterministic classical complexity satisfies
\[
  \CCND(M^{\times n}) \;:=\; \bigl\lceil \log_2 \Ccov(M^{\times n}) \bigr\rceil \;\le\; n \log_2 30 + O(\log n) \;\approx\; 4.9069\,n + O(\log n) \;<\; 5n
\]
for all $n \ge 100$. Thus, proving a linear non-deterministic separation requires first breaking through the fractional barrier $\Cov(f) > 2^{\Ca(f)}$ itself.

\paragraph{Main results.}
We show that strict fractional excess $\Cov(f) > 2^{\Ca(f)}$ is already achievable at depth $h = 4$ on a total Boolean predicate, and we introduce a \emph{dual-polarity Kronecker lifting} that converts this excess directly into an $\Omega(n)$ separation on single-bit total Boolean predicates $F_n \colon \{0, 1\}^n \times \{0, 1\}^n \to \{0, 1\}$, resolving (Q1), (Q2), and (Q3) simultaneously.

\begin{theorem}[Base $4$-round Boolean predicate with $\Cov = 17 > 16$]\label{thm:main-base}
There exists an explicit $4$-round adversarial half-duplex protocol $\Pi_4$ computing a $5$-valued total function $U_4 \colon \mathcal{X} \times \mathcal{Y} \to \{0, 1, 2, 3, 4\}$ ($|\mathcal{X}| = 16, |\mathcal{Y}| = 15$) and a total Boolean predicate $B_{16\times 14} \colon \{0,\dots,15\} \times \{0,\dots,13\} \to \{0, 1\}$ with the exact invariants:
\begin{align*}
  \Ca(B_{16\times 14}) &\;=\; \Ca(U_4) \;=\; 4,\\
  \Covzero(B_{16\times 14}) &\;=\; 9 \;<\; 10 \;=\; \Ccov_0(B_{16\times 14}) \;=\; C^D_0(B_{16\times 14}),\\
  \indep_1(B_{16\times 14}) &\;=\; \Covone(B_{16\times 14}) \;=\; \Ccov_1(B_{16\times 14}) \;=\; C^D_1(B_{16\times 14}) \;=\; 8,\\
  \Cov(B_{16\times 14}) &\;=\; \Cov(U_4) \;=\; 17 \;>\; 16 \;=\; 2^{\Ca(B_{16\times 14})},\\
  \Ccov(B_{16\times 14}) &\;=\; C^D(B_{16\times 14}) \;=\; \Lprot(B_{16\times 14}) \;=\; \Ccov(U_4) \;=\; 18.
\end{align*}
In particular, $\CC(B_{16\times 14}) = \CCND(B_{16\times 14}) = 5 > 4 = \Ca(B_{16\times 14})$.
\end{theorem}

Duplicating the all-zero column $c_0$ of $B_{16\times 14}$ twice yields $B \colon \{0, 1\}^4 \times \{0, 1\}^4 \to \{0, 1\}$ with $\Covzero(B) = 9$ and $\Covone(B) = 8$, whose direct powers immediately give a multi-bit $\Omega(n)$ separation:

\begin{theorem}[Multi-bit direct powers]\label{thm:main-words}
For every $n \ge 1$, the total function $B^{\times n} \colon (\{0, 1\}^4)^n \times (\{0, 1\}^4)^n \to \{0, 1\}^n$ satisfies $\Ca(B^{\times n}) \le 4n$, $\CC(B^{\times n}) \ge \CCND(B^{\times n}) \ge \lceil n \log_2 17 \rceil$, and $\Rzero(B^{\times n}) \ge n \log_2 17$.
\end{theorem}

Crucially, we do \emph{not} need multi-bit outputs or exponentially large tree inputs to achieve a linear gap in the binary input length $n$. Equipping each coordinate of $B$ with a $1$-bit private polarity target $\tau_q, \tau'_q \in \{0, 1\}$ defines the $5$-bit dual-polarity gadget $F_5((\tau, x), (\tau', y)) := \1[\tau = \tau' = B(x, y)]$ on $\{0, 1\}^5 \times \{0, 1\}^5$, whose matrix is the block-diagonal direct sum $F_5 = \overline{B} \oplus B$ with $\Covone(F_5) = 9 + 8 = 17$. Taking its $m$-fold conjunction $F_{5m} := \AND_m \circ F_5^{\times m} = F_5^{\otimes m}$ establishes our main theorem:

\begin{theorem}[Linear gap in input bit-length for single-bit total Boolean predicates]\label{thm:main-predicate}
For every integer $n \ge 5$, set $m := \lfloor n / 5 \rfloor$ and define the total single-bit Boolean predicate $F_n \colon \{0, 1\}^n \times \{0, 1\}^n \to \{0, 1\}$ on the first $5m$ bits of each player's input ($(\vec{\tau}, \vec{x}), (\vec{\tau}', \vec{y}) \in \{0, 1\}^m \times (\{0, 1\}^4)^m$) by
\begin{equation}\label{eq:fn-intro}
  F_n\bigl((\vec{\tau}, \vec{x}, \dots),\, (\vec{\tau}', \vec{y}, \dots)\bigr) \;:=\; \bigwedge_{q=1}^m \1\bigl[\tau_q = \tau'_q = B(x_q, y_q)\bigr] \;=\; \1\Bigl[\vec{\tau} = \vec{\tau}' = B^{\times m}(\vec{x}, \vec{y})\Bigr].
\end{equation}
Then for every $n \ge 5$:
\begin{enumerate}
  \item \textbf{Adversarial half-duplex upper bound:} $\Ca(F_n) \le 4m + 2 \le \frac{4}{5}\,n + 2$.
  \item \textbf{Classical, $1$-non-deterministic, and Las Vegas lower bounds:}
  \[
    \CC(F_n) \;\ge\; \CCND(F_n) \;\ge\; \CConeND(F_n) \;\ge\; \bigl\lceil m \log_2 17 \bigr\rceil, \qquad
    \Rzero(F_n) \;\ge\; m \log_2 17.
  \]
  \item \textbf{Simultaneous linear-in-$n$, multiplicative, and local separations:}
  \[
    \CCloc(F_n) - \Caloc(F_n) = \CC(F_n) - \Ca(F_n)
    \ge \frac{\log_2(17/16)}{5}\,n - O(1) = \Omega(n),
  \]
  \[
    \liminf_{n \to \infty} \frac{\CC(F_n)}{\Ca(F_n)} \;\ge\; \liminf_{n \to \infty} \frac{\Rzero(F_n)}{\Ca(F_n)} \;\ge\; \frac{\log_2 17}{4} \;\approx\; 1.021866 \;>\; 1.
  \]
\end{enumerate}
In particular, the single Boolean predicate family $\{F_n\}$ resolves Open Questions~(Q1), (Q2), and~(Q3) of~\cite{DV25} simultaneously.
\end{theorem}

The underlying mechanism of Theorem~\ref{thm:main-predicate} extends to a general black-box reduction from arbitrary multi-valued functions to single-bit Boolean predicates on $\{0, 1\}^n \times \{0, 1\}^n$:

\begin{theorem}[Black-box diagonal-target lifting]\label{thm:general-lifting}
For any finite total function $U \colon \mathcal{X} \times \mathcal{Y} \to \Sigma$, the single-bit Boolean predicate $P_U \colon (\Sigma \times \mathcal{X}) \times (\Sigma \times \mathcal{Y}) \to \{0, 1\}$ defined by $P_U((\tau, x), (\tau', y)) := \1[\tau = \tau' = U(x, y)]$ satisfies $\Covone(P_U^{\otimes m}) = \Cov(U)^m$ and $\Ca(P_U^{\otimes m}) \le m\,\Ca(U) + 2$ for all $m \ge 1$. Consequently,
\begin{equation}\label{eq:sup-equality}
\begin{aligned}
  \sup_{F \colon \{0, 1\}^n \times \{0, 1\}^n \to \{0, 1\}} \frac{\log_2 \Covone(F)}{\Ca(F)}
  &\;=\;
  \sup_{F \colon \{0, 1\}^n \times \{0, 1\}^n \to \{0, 1\}} \frac{\log_2 \Cov(F)}{\Ca(F)}\\
  &\;=\;
  \sup_{U \colon \mathcal{X} \times \mathcal{Y} \to \Sigma} \frac{\log_2 \Cov(U)}{\Ca(U)}.
\end{aligned}
\end{equation}
\end{theorem}

\section{Preliminaries, Las Vegas Lower Bounds, and the \texorpdfstring{$\frac{4}{5}(5/2)^h$}{4/5 (5/2)\textasciicircum h} Ceiling}\label{sec:prelim}

\subsection{Monochromatic Covering Measures and Las Vegas Complexity}

Let $\mathcal{X}, \mathcal{Y}, \mathcal{Z}$ be finite non-empty sets and $f \colon \mathcal{X} \times \mathcal{Y} \to \mathcal{Z}$ be a total function. A \emph{combinatorial rectangle} $R = A \times B \subseteq \mathcal{X} \times \mathcal{Y}$ is \emph{$z$-monochromatic} if $f(x, y) = z$ for all $(x, y) \in R$. Let $\Lprot(f)$ denote the minimum number of leaves in a classical deterministic protocol tree computing $f$, and $\CC(f)$ its minimum depth ($\CC(f) \ge \lceil \log_2 \Lprot(f)\rceil$). Let $C^D(f)$ (resp.\ $\Ccov(f)$) denote the minimum number of monochromatic rectangles partitioning (resp.\ covering) $\mathcal{X} \times \mathcal{Y}$, and set $\CCND(f) := \lceil \log_2 \Ccov(f)\rceil$. Denote by $\Rzero(f)$ the \emph{public-coin zero-error (Las Vegas) randomized classical complexity} of $f$, i.e., $\inf_{\mathcal{P}} \max_{(x, y)} \E_{T \sim \mathcal{P}}[\mathrm{depth}_T(x, y)]$ over all probability distributions $\mathcal{P}$ on classical deterministic protocol trees $T$ that compute $f$ without error~\cite{KN97}.

For a binary matrix $M \in \{0, 1\}^{\mathcal{X} \times \mathcal{Y}}$, let $\mathcal{R}_1(M)$ denote the family of all $1$-monochromatic rectangles of $M$. Write $\Ccov_1(M)$ and $C^D_1(M)$ for the minimum cover and partition numbers of $M^{-1}(1)$ by rectangles in $\mathcal{R}_1(M)$, $\CConeND(M) := \lceil \log_2 \Ccov_1(M)\rceil$, and $\indep_1(M)$ for the maximum size of a \emph{$1$-fooling set} $F \subseteq M^{-1}(1)$ (no $R \in \mathcal{R}_1(M)$ contains two distinct cells of $F$). The \emph{fractional $1$-covering number} $\Covone(M)$ is the common optimal value of the dual linear programs
\begin{equation}\label{eq:lp-cov1}
\begin{aligned}
  \Covone(M) &\;:=\; \min_{w \ge 0}\left\{\sum_{R \in \mathcal{R}_1(M)} w_R \;:\; \forall (x, y) \in M^{-1}(1),\;\sum_{R \ni (x, y)} w_R \ge 1\right\}\\
  &\;=\; \max_{\mu \ge 0}\left\{\sum_{(x, y) \in M^{-1}(1)} \mu(x, y) \;:\; \forall R \in \mathcal{R}_1(M),\;\mu(R) \le 1\right\},
\end{aligned}
\end{equation}
where $\mu(R) := \sum_{(x, y) \in R} \mu(x, y)$. For Boolean $B \in \{0, 1\}^{\mathcal{X} \times \mathcal{Y}}$, write $\Covzero(B) := \Covone(\overline{B})$, $\Ccov_0(B) := \Ccov_1(\overline{B})$, and $C^D_0(B) := C^D_1(\overline{B})$, where $\overline{B} = \mathbf{J} - B$. For general $f \colon \mathcal{X} \times \mathcal{Y} \to \mathcal{Z}$ with indicator matrices $I_z(f)(x, y) := \1[f(x, y) = z]$, set $\Cov(f) := \sum_{z \in \mathcal{Z}} \Covone(I_z(f)) \le \Ccov(f) \le C^D(f) \le \Lprot(f) \le 2^{\CC(f)}$.

\begin{lemma}[Kronecker multiplicativity, block-diagonal additivity, and Las Vegas bound]\label{lem:kronecker-cov}\leavevmode
\begin{enumerate}
  \item For any non-zero binary matrices $P \in \{0, 1\}^{\mathcal{X}_1 \times \mathcal{Y}_1}$ and $Q \in \{0, 1\}^{\mathcal{X}_2 \times \mathcal{Y}_2}$, the Kronecker product $(P \otimes Q)((x_1, x_2), (y_1, y_2)) \allowbreak := P(x_1, y_1)\,Q(x_2, y_2)$ satisfies $\Covone(P \otimes Q) = \Covone(P)\cdot \Covone(Q)$.
  \item Let $D = \bigoplus_{\tau \in \Sigma} D_\tau$ be a block-diagonal binary matrix with identically zero off-diagonal blocks. Then $\Covone(D) = \sum_{\tau \in \Sigma} \Covone(D_\tau)$ and $\Ccov_1(D) = \sum_{\tau \in \Sigma} \Ccov_1(D_\tau)$.
  \item \emph{(Cf.~\cite{KKN95}.)} Every non-zero Boolean predicate $M \colon \mathcal{X} \times \mathcal{Y} \to \{0, 1\}$ satisfies $\Rzero(M) \ge \log_2 \Covone(M)$, and every total function $f \colon \mathcal{X} \times \mathcal{Y} \to \mathcal{Z}$ satisfies $\Rzero(f) \ge \log_2 \Cov(f)$.
\end{enumerate}
\end{lemma}

\begin{proof}
1. Product weights $w_{R_1 \times R_2} := w_{R_1}^{(P)} w_{R_2}^{(Q)}$ give $\Covone(P \otimes Q) \le \Covone(P)\,\Covone(Q)$. Conversely, if $A \times B \in \mathcal{R}_1(P \otimes Q)$ is non-empty, then for every $x_1 \in \proj_1(A)$ and $y_1 \in \proj_1(B)$ there exist $x_2, y_2$ with $(x_1, x_2) \in A$ and $(y_1, y_2) \in B$, so $P(x_1, y_1)\,Q(x_2, y_2) = 1$, forcing $\proj_1(A) \times \proj_1(B) \in \mathcal{R}_1(P)$ and similarly $\proj_2(A) \times \proj_2(B) \in \mathcal{R}_1(Q)$. If $\mu_P, \mu_Q$ are optimal dual measures in~\eqref{eq:lp-cov1}, then $(\mu_P \otimes \mu_Q)(A \times B) \le \mu_P(\proj_1(A) \times \proj_1(B))\cdot \mu_Q(\proj_2(A) \times \proj_2(B)) \le 1$, giving $\Covone(P \otimes Q) \ge \Covone(P)\,\Covone(Q)$.

2. Any rectangle $A \times B \in \mathcal{R}_1(D)$ containing $1$-entries $(a_1, b_1)$ in block $\tau_1$ and $(a_2, b_2)$ in block $\tau_2 \neq \tau_1$ would contain $(a_1, b_2)$ in the $(\tau_1, \tau_2)$ zero off-diagonal block, a contradiction.

3. Let $\mu_z$ be an optimal dual witness for $\Covone(I_z(f))$ supported on $f^{-1}(z)$. For the first claim, restrict to $z = 1$ ($W := \Covone(M)$) and set $p(x, y) := \mu_1(x, y)/W$ on $M^{-1}(1)$; for the second claim, set $W := \Cov(f)$ and $p(x, y) := \mu_{f(x, y)}(x, y)/W$ on $\mathcal{X} \times \mathcal{Y}$. In either case, $p$ is a probability distribution with $p(R) \le 1/W$ on every monochromatic rectangle $R$. For any deterministic protocol tree $T$ computing $f$ without error, its leaves $\ell \in L(T)$ have depths $d_\ell$ satisfying Kraft's inequality $\sum_\ell 2^{-d_\ell} = 1$, while $q_\ell := p(R_\ell) \in [0, 1/W]$ satisfies $\sum_\ell q_\ell = 1$. By Jensen's inequality on $\log_2$,
\[
  \sum_{\ell : q_\ell > 0} q_\ell\bigl(\log_2 q_\ell + d_\ell\bigr) \;=\; -\sum_{\ell : q_\ell > 0} q_\ell \log_2 \frac{2^{-d_\ell}}{q_\ell} \;\ge\; -\log_2\left(\sum_{\ell : q_\ell > 0} 2^{-d_\ell}\right) \;\ge\; 0,
\]
whence $\E_{(x, y)\sim p}[\mathrm{depth}_T(x, y)] = \sum_\ell q_\ell d_\ell \ge \sum_{\ell : q_\ell > 0} q_\ell \log_2(1/q_\ell) \ge \log_2 W$. Averaging over $T \sim \mathcal{P}$ yields $\Rzero \ge \log_2 W$.
\end{proof}

\subsection{Adversarial Half-Duplex Model and the Universal \texorpdfstring{$\frac{4}{5}(5/2)^h$}{4/5 (5/2)\textasciicircum h} Bound}

We follow the exact formalization of half-duplex protocols (both global and local) with a malicious adversary given in~\cite{HIMS18} and~\cite[Definitions~4, 5, and~7]{DV25}.

\begin{definition}[Half-duplex protocol with malicious adversary~{\cite{HIMS18,DV25}}]\label{def:hd-protocol}
A \emph{half-duplex communication protocol} over $\mathcal{X} \times \mathcal{Y}$ with output set $\mathcal{Z}$ is a pair of finite rooted $4$-ary trees $(T_A, T_B)$:
\begin{itemize}
  \item Every internal vertex $u$ of $T_A$ (resp.\ $v$ of $T_B$) is labeled by an action function $a_u \colon \mathcal{X} \to \{\mathrm{send}(0), \mathrm{send}(1), \mathrm{receive}\}$ (resp.\ $b_v \colon \mathcal{Y} \to \{\mathrm{send}(0), \mathrm{send}(1), \mathrm{receive}\}$), and its four outgoing edges are labeled by $\{\texttt{s0}, \texttt{s1}, \texttt{r0}, \texttt{r1}\}$.
  \item In a \emph{(global) protocol}, every leaf of $T_A$ and $T_B$ is labeled by a constant symbol in $\mathcal{Z}$ (in a \emph{local protocol}, leaves of $T_A$ are labeled by functions $p \colon \mathcal{X} \to \mathcal{Z}$ and leaves of $T_B$ by $q \colon \mathcal{Y} \to \mathcal{Z}$).
\end{itemize}
On input $(x, y) \in \mathcal{X} \times \mathcal{Y}$, tokens start at the roots of $T_A$ and $T_B$. From internal vertices $(u, v)$ with chosen actions $\alpha = a_u(x)$ and $\beta = b_v(y)$, the tokens advance in one round as follows:
\begin{enumerate}
  \item if $\alpha = \mathrm{send}(i)$ and $\beta = \mathrm{receive}$, Alice traverses $\texttt{s}i$ and Bob traverses $\texttt{r}i$;
  \item if $\alpha = \mathrm{receive}$ and $\beta = \mathrm{send}(j)$, Alice traverses $\texttt{r}j$ and Bob traverses $\texttt{s}j$;
  \item if $\alpha = \mathrm{send}(i)$ and $\beta = \mathrm{send}(j)$ (\emph{spent round}), Alice traverses $\texttt{s}i$ and Bob traverses $\texttt{s}j$;
  \item if $\alpha = \beta = \mathrm{receive}$ (\emph{silent round}), an adversary chooses an arbitrary pair $(i, j) \in \{0, 1\}^2$, and Alice traverses $\texttt{r}j$ while Bob traverses $\texttt{r}i$.
\end{enumerate}
Execution halts as soon as at least one token reaches a leaf. The protocol computes a partial function $f$ if for all $(x, y) \in \mathrm{dom}(f)$ and all adversarial choices $(i, j) \in \{0, 1\}^2$ in silent rounds, both tokens reach leaves simultaneously and output $f(x, y)$ (for local protocols, $p(x) = q(y) = f(x, y)$). The minimum depth $\max(\mathrm{depth}(T_A), \mathrm{depth}(T_B))$ is denoted $\Ca(f)$ (and $\Caloc(f)$ in the local model; similarly $\CCloc(f)$ classically). By~\cite[Lemmas~2 and~3]{DV25}, for \emph{every total function} $f$, $\CCloc(f) = \CC(f)$ and $\Caloc(f) = \Ca(f)$.
\end{definition}

\begin{lemma}[Universal fractional ceiling for adversarial half-duplex protocols]\label{lem:universal-five-halves}
For every integer $h \ge 1$ and every total function $f \colon \mathcal{X} \times \mathcal{Y} \to \mathcal{Z}$ with $\Ca(f) \le h$,
\begin{equation}\label{eq:five-halves-bound}
  \Cov(f) \;\le\; 2 \cdot \left(\frac{5}{2}\right)^{h - 1} \;=\; \frac{4}{5}\cdot \left(\frac{5}{2}\right)^h.
\end{equation}
In particular, $\Ca(f) \le 3$ implies $\Cov(f) \le \frac{25}{2} = 12.5$, and every non-constant total function $f$ satisfies $\frac{\log_2 \Cov(f)}{\Ca(f)} \le \log_2 \frac{5}{2} \approx 1.321928$.
\end{lemma}

\begin{proof}
We induct on $h \ge 1$. Let $(T_A, T_B)$ compute $f$ in depth $h$, and partition $\mathcal{X} = X_0 \sqcup X_1 \sqcup X_{\actr}$ and $\mathcal{Y} = Y_0 \sqcup Y_1 \sqcup Y_{\actr}$ according to the root actions $\mathrm{send}(0), \mathrm{send}(1), \mathrm{receive}$.

For $h = 1$: if $X_{\actr} \neq \varnothing$ and $Y_{\actr} \neq \varnothing$, then on $(x, y) \in X_{\actr} \times Y_{\actr}$ all four silent transitions $(\texttt{r}j, \texttt{r}i)$ ($i, j \in \{0, 1\}$) must reach leaves with a single label $c \in \mathcal{Z}$. Then for any $x' \in X_i$, on $(x', y) \in X_i \times Y_{\actr}$ Bob reaches $\texttt{r}i$ with label $c$, forcing Alice's leaf $\texttt{s}i$ to have label $c$; symmetrically all reachable leaves have label $c$, so $f \equiv c$ and $\Cov(f) = 1 \le 2$. If $X_{\actr} = \varnothing$, Alice's Round-$1$ leaf depends only on $x \in X_0 \sqcup X_1$, giving at most two horizontal monochromatic strips and $\Cov(f) \le 2$; the case $Y_{\actr} = \varnothing$ is symmetric.

For $h \ge 2$, following~\cite[Theorem~13]{HIMS18}, consider the five rectangles
\[
  R_{ab} \;:=\; (X_a \cup X_{\actr}) \times (Y_b \cup Y_{\actr}) \quad (a, b \in \{0, 1\}), \qquad
  R_{\mathrm{sp}} \;:=\; (X_0 \cup X_1) \times (Y_0 \cup Y_1).
\]
On each $R_{ab}$, fixing the Round-$1$ silent choice so that Alice receives $b$ and Bob receives $a$ makes Alice's Round-$1$ event depend only on $x \in X_a \cup X_{\actr}$ ($\texttt{s}a$ on $X_a$, $\texttt{r}b$ on $X_{\actr}$) and Bob's only on $y \in Y_b \cup Y_{\actr}$ ($\texttt{s}b$ on $Y_b$, $\texttt{r}a$ on $Y_{\actr}$); likewise on $R_{\mathrm{sp}}$ Alice's event is $\texttt{s}a$ on $X_a$ and Bob's is $\texttt{s}b$ on $Y_b$. Thus Round~$1$ can be omitted on every $R \in \mathcal{F} := \{R_{00}, R_{11}, R_{01}, R_{10}, R_{\mathrm{sp}}\}$, giving $\Ca(f|_R) \le h - 1$. Every cell of $(X_0 \sqcup X_1 \sqcup X_{\actr}) \times (Y_0 \sqcup Y_1 \sqcup Y_{\actr})$ is covered by $\mathcal{F}$ at least twice ($X_{\actr} \times Y_{\actr}$ four times, the remaining eight cells twice), so averaging optimal fractional covers with weight $\frac{1}{2}$ yields $\Cov(f) \le \frac{1}{2}\sum_{R \in \mathcal{F}} \Cov(f|_R) \le \frac{5}{2} \cdot 2\left(\frac{5}{2}\right)^{h-2} = 2\left(\frac{5}{2}\right)^{h-1}$.
\end{proof}

\section{The 4-Round Protocol \texorpdfstring{$\Pi_4$}{Pi\_4} and the Predicate \texorpdfstring{$B_{16\times 14}$}{B\_\{16x14\}}}\label{sec:base-predicate}

\subsection{Construction of \texorpdfstring{$\Pi_4$}{Pi\_4}, \texorpdfstring{$U_4$}{U\_4}, and \texorpdfstring{$B_{16\times 14}$}{B\_\{16x14\}}}

We construct $\Pi_4$ with one genuinely half-duplex round followed by a depth-$3$ classical protocol tree whose Round-$4$ speaker is always opposite to its Round-$3$ speaker.

\begin{construction}[Last-round-inverted $4$-round protocol $\Pi_4$]\label{constr:pi-frac4}
Consider the complete binary tree of depth $3$ (governing Rounds $2, 3, 4$) with internal nodes $v \in \{1, \dots, 7\}$ (root $v = 1$, children $2v$ on bit $0$ and $2v + 1$ on bit $1$) and eight leaves $\ell = v - 8 \in \{0, \dots, 7\}$ indexed by $(r_2 r_3 r_4)_2 = 4 r_2 + 2 r_3 + r_4$:
\begin{itemize}
  \item \textbf{Round 2 ($v = 1$):} Bob sends $r_2 \in \{0, 1\}$, Alice receives.
  \item \textbf{Round 3 ($v \in \{2, 3\}$):} if $r_2 = 0$ ($v = 2$), Alice sends $r_3$; if $r_2 = 1$ ($v = 3$), Bob sends $r_3$.
  \item \textbf{Round 4 ($v \in \{4, 5, 6, 7\}$):} the player \emph{opposite} to the Round-$3$ speaker sends $r_4 \in \{0, 1\}$: if $r_2 = 0$ ($v \in \{4, 5\}$), Bob sends $r_4$; if $r_2 = 1$ ($v \in \{6, 7\}$), Alice sends $r_4$.
\end{itemize}
A suffix strategy of Alice is $\psi = (a_2, a_6, a_7) \in \{0, 1\}^3$ ($|\Psi| = 8$), and a suffix strategy of Bob is $\phi = (b_1, b_3, b_4, b_5) \in \{0, 1\}^4$ ($|\Phi| = 16$). Let $\ell(\psi, \phi) \in \{0, \dots, 7\}$ be the leaf reached by $(\psi, \phi)$, and designate all four even leaves $S_{\mathrm{sil}} := \{0, 2, 4, 6\}$ ($r_4 = 0$) as \emph{silent leaves}. Define the silence-compatible suffix sets:
\begin{align*}
  \Psi_{\mathrm{rec}} &\;:=\; \bigl\{\psi = (a_2, a_6, a_7) \in \Psi : a_6 = a_7 = 0\bigr\} \qquad (|\Psi_{\mathrm{rec}}| = 2),\\
  \Phi_{\mathrm{rec}} &\;:=\; \bigl\{\phi = (b_1, b_3, b_4, b_5) \in \Phi : b_1 = 0 \implies b_4 = b_5 = 0\bigr\} \qquad (|\Phi_{\mathrm{rec}}| = 2 + 8 = 10).
\end{align*}
For \emph{every} $(\psi, \phi) \in \Psi_{\mathrm{rec}} \times \Phi_{\mathrm{rec}}$, if $b_1 = 0$ then Round~$4$ visits $v \in \{4, 5\}$ where Bob sends $r_4 = b_v = 0$, while if $b_1 = 1$ then Round~$4$ visits $v \in \{6, 7\}$ where Alice sends $r_4 = a_v = 0$; hence always $r_4 = 0$.

Define the raw input sets $\mathcal{X}_0 := (\{\actr\} \times \Psi_{\mathrm{rec}}^2) \sqcup (\{\acts\} \times \{0, 1\} \times \Psi)$ ($|\mathcal{X}_0| = 20$) and $\mathcal{Y}_0 := (\{\actr\} \times \Phi_{\mathrm{rec}}^2) \sqcup (\{\acts\} \times \{0, 1\} \times \Phi)$ ($|\mathcal{Y}_0| = 132$). In Round~$1$, $(\actr, \xi_0, \xi_1)$ chooses $\mathrm{receive}$ and runs $\xi_k$ upon observing $\texttt{r}k$ ($k \in \{0, 1\}$), while $(\acts, c, \xi)$ chooses $\mathrm{send}(c)$ and runs $\xi$. At depth~$4$, both players recover $(r_2, r_3, r_4)$: labeling all $r_4 = 0$ leaves by $0$ and leaves $\{1, 3, 5, 7\}$ by $\{1, 2, 3, 4\}$ defines $U_{\mathrm{raw}} \colon \mathcal{X}_0 \times \mathcal{Y}_0 \to \{0, 1, 2, 3, 4\}$, while outputting $r_4 \in \{0, 1\}$ defines $B_{\mathrm{raw}}(x, y) := \1[U_{\mathrm{raw}}(x, y) > 0]$.
\end{construction}

\begin{lemma}[Correctness against a malicious adversary]\label{lem:pi-frac4-correct}
Under Definition~\ref{def:hd-protocol}, $\Pi_4$ computes $U_{\mathrm{raw}}$ and $B_{\mathrm{raw}}$ in depth $4$ against every malicious adversary. Removing duplicate rows and columns yields $U_4 \in \{0, 1, 2, 3, 4\}^{16 \times 15}$ and $B_{16\times 14} \in \{0, 1\}^{16 \times 14}$ with $\Ca(B_{16\times 14}) \le \Ca(U_4) \le 4$.
\end{lemma}

\begin{proof}
Rounds $2$--$4$ are strictly classical, so any suffix pair $(\psi', \phi')$ reaches matching depth-$4$ leaves on $(r_2, r_3, r_4)$ simultaneously. On $(\actr, \psi_0, \psi_1)$ vs.\ $(\actr, \phi_0, \phi_1)$ (silent Round~$1$), for every adversarial choice $(i, j) \in \{0, 1\}^2$ we have $(\psi_j, \phi_i) \in \Psi_{\mathrm{rec}} \times \Phi_{\mathrm{rec}}$, so $r_4 = 0$ and both players output $0$. On normal rounds ($(\acts, c, \psi)$ vs.\ $(\actr, \phi_0, \phi_1)$ or vice versa) the receiver deterministically observes the sent bit and both run the same suffix pair ($\ell(\psi, \phi_c)$ or $\ell(\psi_d, \phi)$); on spent rounds ($(\acts, c, \psi)$ vs.\ $(\acts, d, \phi)$) both observe $\ell(\psi, \phi)$.
\end{proof}

\subsection{Exact Analysis of \texorpdfstring{$B_{16\times 14}$}{B\_\{16x14\}}: Proof of Theorems~\ref{thm:main-base} and~\ref{thm:main-words}}

In Construction~\ref{constr:pi-frac4}, the Round-$4$ bit reached by suffix pair $\psi = (a_2, a_6, a_7) \in \Psi$ and $\phi = (b_1, b_3, b_4, b_5) \in \Phi$ is explicitly
\[
  r_4(\psi, \phi) \;=\; (1 - b_1)\, b_{4 + a_2} + b_1\, a_{6 + b_3}.
\]
Under the encodings $\psi = a_2 + 2 a_6 + 4 a_7 \in \{0,\dots,7\}$ and $\phi = b_1 + 2 b_3 + 4 b_4 + 8 b_5 \in \{0,\dots,15\}$, we have $\Psi_{\mathrm{rec}} = \{0, 1\}$ and $\Phi_{\mathrm{rec}} = \{0, 1, 2, 3, 5, 7, 9, 11, 13, 15\}$. On $\Phi_{\mathrm{rec}}$, $r_4(\psi, \phi)$ takes only three distinct column profiles $q_0(\psi) \equiv 0$ ($\phi \in \{0, 2\}$), $q_1(\psi) = a_6$ ($b_1 = 1, b_3 = 0$, i.e., $\phi \in \{1, 5, 9, 13\}$), and $q_2(\psi) = a_7$ ($b_1 = 1, b_3 = 1$, i.e., $\phi \in \{3, 7, 11, 15\}$), which agree on all non-zero leaves $(r_2, r_3)$ in $U_{\mathrm{raw}}$ as well. Eliminating duplicate $\Phi_{\mathrm{rec}}$-actions therefore reduces $Y_{\actr} = \{\actr\} \times \Phi_{\mathrm{rec}}^2$ to the nine columns $C_{\mathrm{left}} = \{c_{3u+v} := (\actr, q_u, q_v) : u, v \in \{0, 1, 2\}\}$. On $C_{\mathrm{left}}$, all rows in $X_{\actr} = \{\actr\} \times \Psi_{\mathrm{rec}}^2$ vanish, $(\acts, 0, \psi)$ evaluates to $(0, 0, 0, a_6, a_6, a_6, a_7, a_7, a_7)$, and $(\acts, 1, \psi)$ evaluates to $(0, a_6, a_7, 0, a_6, a_7, 0, a_6, a_7)$; in particular, $(\acts, c, \psi)$ with $\psi \in \Psi_{\mathrm{rec}}$ ($a_6 = a_7 = 0$) yields $(0,\dots,0)$ on $C_{\mathrm{left}}$, matching $r_0$ (for $a_2 = 0$) or $r_3$ (for $a_2 = 1$) everywhere on $Y_{\acts}$ as well.

Among the remaining columns $Y_{\acts} = \{\acts\} \times \{0, 1\} \times \Phi$, any $\phi$ with $b_1 = 1$ gives $r_4 = a_{6 + b_3}$ independently of $d$, duplicating $(q_1, q_1)$ ($c_4$) or $(q_2, q_2)$ ($c_8$). For $b_1 = 0$, $(b_4, b_5) = (0, 0)$ yields $r_4 \equiv 0$ (duplicating $c_0$); $(b_4, b_5) = (1, 1)$ ($\phi = 12$) gives $r_4 \equiv 1$ for both $d \in \{0, 1\}$ in $B_{\mathrm{raw}}$, yielding the single all-ones column $c_{11} := (\acts, 0, 12)$ of $B_{16\times 14}$ (whereas in $U_4$ leaf $(0, a_2, 1)$ outputs $1$ when $a_2 = 0$ and $3$ when $a_2 = 1$, so $(\acts, 0, 12)$ and $(\acts, 1, 12)$ differ on $r_1, r_2$, giving $16 \times 15$ for $U_4$); finally, $(b_4, b_5) \in \{(1, 0), (0, 1)\}$ ($\phi \in \{4, 8\}$) for $d \in \{0, 1\}$ depend on $a_2$ (respectively $x \in X_{\actr}$'s bit $\psi_d$) and yield the four distinct columns $c_9, c_{10}, c_{12}, c_{13}$. Removing all duplicates leaves the $16$ rows $r_0,\dots,r_3$ ($(\actr, 0, 0), (\actr, 0, 1), (\actr, 1, 0), (\actr, 1, 1)$), $r_4,\dots,r_9$ ($(\acts, 0, \psi)$ for $\psi \in \{2,\dots,7\}$), $r_{10},\dots,r_{15}$ ($(\acts, 1, \psi)$ for $\psi \in \{2,\dots,7\}$), and the $14$ columns $C_{\mathrm{left}} = \{c_0,\dots,c_8\}$ together with $C_{\mathrm{right}} = \{c_9,\dots,c_{13}\}$ given by $(\acts, 0, 4), (\acts, 0, 8), (\acts, 0, 12), (\acts, 1, 4), (\acts, 1, 8)$, forming the explicit matrix
\begin{equation}\label{eq:b16-matrix}
\begin{array}{r@{\;:\;}l@{\qquad\qquad}r@{\;:\;}l}
  r_{00} & \texttt{000000000 10110} & r_{08} & \texttt{000111111 10110} \\
  r_{01} & \texttt{000000000 10101} & r_{09} & \texttt{000111111 01101} \\
  r_{02} & \texttt{000000000 01110} & r_{10} & \texttt{010010010 10110} \\
  r_{03} & \texttt{000000000 01101} & r_{11} & \texttt{010010010 01101} \\
  r_{04} & \texttt{000111000 10110} & r_{12} & \texttt{001001001 10110} \\
  r_{05} & \texttt{000111000 01101} & r_{13} & \texttt{001001001 01101} \\
  r_{06} & \texttt{000000111 10110} & r_{14} & \texttt{011011011 10110} \\
  r_{07} & \texttt{000000111 01101} & r_{15} & \texttt{011011011 01101}
\end{array}
\end{equation}
Notice that column $c_0$ is identically $0$ and column $c_{11}$ is identically $1$. Moreover, on $C_{\mathrm{left}}$ every row is a linear combination of four indicators (those of $r_0, r_4, r_6, r_{10}, r_{12}$, which span dimension~$4$ since $r_8 = r_4 + r_6$ and $r_{14} = r_{10} + r_{12}$), while on $C_{\mathrm{right}}$ every row lies in $\operatorname{span}\{(1,0,1,1,0), (1,0,1,0,1), (0,1,1,1,0), (0,1,1,0,1)\}$ (of dimension~$3$ since $c_9 + c_{10} = c_{12} + c_{13} = c_{11}$). Hence $\operatorname{rank}_{\R}(B_{16\times 14}) = \operatorname{rank}_{\R}(\overline{B}_{16\times 14}) = 7$ and $\operatorname{rank}_{\R}(B_{16\times 14}) + \operatorname{rank}_{\R}(\overline{B}_{16\times 14}) = 14 \le 16 < 17 = \Cov(B_{16\times 14})$, confirming the real-rank vs.\ fractional-covering separation required by~\cite{KupIPmal}.

\begin{proof}[Proof of Theorem~\ref{thm:main-base}]
\textbf{Step 1: $\indep_1(B_{16\times 14}) \ge 8$.}
Take the eight $1$-cells
\[
  F_1 \;:=\; \bigl\{(0, 9),\; (1, 13),\; (2, 12),\; (3, 10),\; (4, 3),\; (6, 6),\; (10, 1),\; (12, 2)\bigr\} \;\subset\; B_{16\times 14}^{-1}(1).
\]
Rows $r_0,\dots,r_3$ vanish on $C_{\mathrm{left}}$, separating the first four cells from the last four. On rows $(0, 1, 2, 3)$ and columns $(9, 13, 12, 10)$ the submatrix is $\begin{psmallmatrix}1&0&1&0\\1&1&0&0\\0&0&1&1\\0&1&0&1\end{psmallmatrix}$, where every pair of diagonal entries is separated by a zero ($r_0[13]=r_2[9]=r_0[10]=r_1[12]=r_1[10]=r_3[12]=0$). On rows $\{4, 6, 10, 12\}$ and columns $\{3, 6, 1, 2\}$ the submatrix is $I_4$. Thus $\indep_1(B_{16\times 14}) \ge 8$, and each active symbol $\tau \in \{1, 2, 3, 4\}$ of $U_4$ similarly has $\indep_1(I_\tau(U_4)) \ge 2$.

\textbf{Step 2: $\Covzero(B_{16\times 14}) = 9$ via a triangle-free $18$-cell dual witness and a half-integral cover.}
Select the $18$ zero-entries
\begin{equation}\label{eq:w0-en}
\begin{aligned}
  W_0 \;:=\; \bigl\{&(1, 10),\; (1, 12),\; (2, 13),\; (4, 8),\; (5, 8),\; (6, 4),\; (7, 4),\; (8, 2),\; (9, 1),\\
                    &(9, 9),\; (10, 5),\; (11, 5),\; (12, 7),\; (13, 7),\; (14, 10),\; (14, 13),\; (15, 6),\; (15, 9)\bigr\}.
\end{aligned}
\end{equation}
In the $0$-compatibility graph $G(W_0)$ (joining $(r, c)$ and $(r', c')$ iff $B[r, c'] = B[r', c] = 0$), every $0$-rectangle intersects $W_0$ in a clique. Setting $K := \{(1, 10), (1, 12), (2, 13)\}$:
\begin{itemize}
  \item Inside $K$, only $\{(1, 10), (1, 12)\}$ is an edge ($B[1, 13] = 1$), and no vertex $(r, c) \in W_0 \setminus K$ is adjacent to both $(1, 10)$ and $(1, 12)$ because $r_1$ is the \emph{unique} row of $B_{16\times 14}$ with $B[r, 10] = B[r, 12] = 0$.
  \item On $W_0 \setminus K$, the edges consist solely of five isolated pairs $e_1 = \{(4,8),(5,8)\}$, $e_2 = \{(6,4),(7,4)\}$, $e_4 = \{(10,5),(11,5)\}$, $e_5 = \{(12,7),(13,7)\}$, $e_6 = \{(14,10),(14,13)\}$, and the $5$-vertex path $(8,2)-(9,1)-(9,9)-(15,9)-(15,6)$ (since $B[4,4]=B[6,2]=B[8,8]=1$; $B[4,5]=B[6,6]=B[6,7]=B[8,5]=B[8,6]=B[8,7]=B[10,4]=B[12,8]=B[15,1]=B[15,2]=1$; $r_{14}$ has $1$s in $\{1,2,4,5,7,8,9\}$; and $B[8,9]=B[9,6]=1$), which is a forest.
  \item No edge of $G(W_0 \setminus K)$ forms a triangle with a vertex of $K$: in each even--odd row pair $e_1, e_2, e_4, e_5$ and $\{(8,2),(9,1)\}$, the even row has $B[r_{\mathrm{even}}, 12] = 1$ while the odd row has $B[r_{\mathrm{odd}}, 10] = B[r_{\mathrm{odd}}, 13] = 1$; on $e_6$, $B[2,10] = B[1,13] = 1$; and neither $(9,9)$ nor $(15,9)$ has any neighbor in $K$ since $B[1,9] = B[2,9] = 1$.
\end{itemize}
Hence $\omega(G(W_0)) = 2$, so putting dual weight $\frac{1}{2}$ on each cell of $W_0$ gives $\Covzero(B_{16\times 14}) \ge \frac{18}{2} = 9$.

Conversely, $\Covzero(B_{16\times 14}) \le 9$ is certified by $14$ zero-rectangles of total weight $4 \cdot 1 + 10 \cdot \frac{1}{2} = 9$:
\begin{itemize}
  \item weight $1$: $\{0..5\}\times\{0,1,2,6,7,8\}$, $\{0..3,6,7\}\times\{0..5\}$, $\{0..3,10,11\}\times\{0,2,3,5,6,8\}$, $\{0..3,12,13\}\times\{0,1,3,4,6,7\}$;
  \item weight $\frac{1}{2}$: $\{0,1,4,6,8\}\times\{0,1,2,10\}$, $\{0,2,4,6,8\}\times\{0,1,2,13\}$, $\{1,3,5,7,9\}\times\{0,1,2,12\}$, $\{2,3,5,7,9\}\times\{0,1,2,9\}$, $\{0,1,10,12,14\}\times\{0,3,6,10\}$, $\{0,2,10,12,14\}\times\{0,3,6,13\}$, $\{1,3,11,13,15\}\times\{0,3,6,12\}$, $\{2,3,11,13,15\}\times\{0,3,6,9\}$, $\{0,4,6,8,10,12,14\}\times\{0,10,13\}$, $\{3,5,7,9,11,13,15\}\times\{0,9,12\}$.
\end{itemize}
Comparing with~\eqref{eq:b16-matrix}, every listed rectangle is $0$-monochromatic, and every zero-entry of $B_{16\times 14}$ receives weight at least~$1$: on $C_{\mathrm{left}}$, rows $\{0..3\}$ lie in all four weight-$1$ rectangles, the zero blocks of $\{4,5\}$, $\{6,7\}$, $\{10,11\}$, $\{12,13\}$ each lie in one weight-$1$ rectangle, $\{8,9\} \times \{0,1,2\}$ is covered twice by the first four weight-$\frac{1}{2}$ rectangles, and $\{14,15\} \times \{0,3,6\}$ is covered twice by the next four; on $C_{\mathrm{right}}$ ($c_{11} \equiv 1$), every even-row zero in $\{10, 13\}$ and every odd-row zero in $\{9, 12\}$ appears in at least two weight-$\frac{1}{2}$ rectangles, while $(1,10), (1,12), (2,9), (2,13)$ each appear in two. Thus $\Cov(B_{16\times 14}) \ge 9 + 8 = 17$ (and $\Cov(U_4) \ge 9 + 4\cdot 2 = 17$). By Lemma~\ref{lem:universal-five-halves}, $\Ca \le 3$ would force $\Cov \le 12.5 < 17$, proving $\Ca(B_{16\times 14}) = \Ca(U_4) = 4$.

\textbf{Step 3: Integral invariants and matching $18$-leaf classical protocol.}
Suppose for contradiction that $\{R_1, \dots, R_9\}$ covers $B_{16\times 14}^{-1}(0)$ with $9$ zero-rectangles. Because $|W_0| = 18$ and $\omega(G(W_0)) = 2$, the intersections $e_s := R_s \cap W_0$ ($s = 1,\dots,9$) must form a perfect matching $M$ of $G(W_0)$. Inspect the three additional zero-cells $z_1 := (2, 9)$, $z_2 := (9, 12)$, and $z_3 := (15, 12)$: since $B[2, 12] = 1$, $z_1$ cannot share a $0$-rectangle with either $z_2$ or $z_3$. Let $e_A := \{(9,1),(9,9)\}$, $e_C := \{(9,9),(15,9)\}$, and $e_B := \{(15,6),(15,9)\}$ be the edges of $P_4 = (9,1)-(9,9)-(15,9)-(15,6)$ in $G(W_0)$. Direct inspection of~\eqref{eq:b16-matrix} shows that:
\begin{itemize}
  \item no vertex of $W_0$ in an even row is $0$-compatible with $z_1 = (2,9)$ because $B[r_{\mathrm{even}}, 9] = 1$, and neither $(1,10)$ nor $(1,12)$ is $0$-compatible with $z_1$ because $B[2,10] = B[2,12] = 1$; thus the only vertices of $W_0$ compatible with $z_1$ are $(2,13)$, $(5,8)$, $(7,4)$, $(9,1)$, $(9,9)$, $(11,5)$, $(13,7)$, $(15,6)$, and $(15,9)$, whose induced edges in $G(W_0)$ are precisely $e_A, e_B, e_C$;
  \item since $r_9$ has $1$s in columns $\{3..8,10,11,13\}$ and $c_{12}$ has $1$s in all even rows and $r_2$, the only vertices of $W_0$ compatible with $z_2 = (9,12)$ are $(1,12), (9,1), (9,9), (15,9)$, whose induced edges in $G(W_0)$ are $\{(1,12),(9,1)\}, e_A, e_C$;
  \item since $r_{15}$ vanishes only on columns $\{0,3,6,9,12\}$ and $c_{12}$ vanishes on odd rows $r \neq 1$ together with $r_1$, the only vertices of $W_0$ compatible with $z_3 = (15,12)$ are $(1,12), (9,9), (15,6), (15,9)$, whose induced edges in $G(W_0)$ are $\{(1,12),(15,6)\}, e_B, e_C$.
\end{itemize}
Because $(9,9)$ and $(15,9)$ each have degree~$2$ in $G(W_0)$ (namely along $P_4$), every perfect matching $M$ satisfies either $e_C \notin M$ or $e_C \in M$. If $e_C \notin M$, then $e_A, e_B \in M$, forcing $\{(1,12),(9,1)\}, \{(1,12),(15,6)\} \notin M$; then $z_2$ can only lie in the rectangle of $e_A$ and $z_3$ only in the rectangle of $e_B$, making both rectangles $0$-incompatible with $z_1$ and leaving $z_1$ uncovered. If $e_C \in M$, then $e_A, e_B \notin M$, so $z_1$ must lie in the rectangle of $e_C$; since $B[2,12]=1$, neither $z_2$ nor $z_3$ can share that rectangle, forcing both $\{(1,12),(9,1)\} \in M$ and $\{(1,12),(15,6)\} \in M$, which is impossible because they share $(1,12)$. Consequently $\Ccov_0(B_{16\times 14}) \ge 10$, while $\Ccov_1(B_{16\times 14}) \ge \indep_1 = 8$ gives $\Ccov(B_{16\times 14}) \ge 18$.

A matching $18$-leaf classical protocol ($10$ zero-leaves, $8$ one-leaves, also resolving $U_4$) starts with Bob sending $1$ bit separating $C_{\mathrm{left}}$ from $C_{\mathrm{right}}$: on $C_{\mathrm{right}}$ ($4$ distinct row profiles), Alice sends $2$ bits and Bob outputs in $1$ bit ($8$ leaves); on $C_{\mathrm{left}}$ ($c = 3u + v$ with $u, v \in \{0, 1, 2\}$), Alice sends $1$ bit separating $\{r_0,\dots,r_9\}$ (depending on $u$, zero at $u = 0$) from $\{r_{10},\dots,r_{15}\}$ (depending on $v$, zero at $v = 0$), and in each branch $5$ leaves resolve the ternary coordinate ($1$ leaf for $0$, and $2+2$ leaves for $1, 2$). Thus $\Ccov = C^D = \Lprot = 18$ for $B_{16\times 14}$ (and $\Ccov_0 = 10, \Ccov_1 = 8$, hence $\Ccov(U_4) = 18$ as well).
\end{proof}

\begin{proof}[Proof of Theorem~\ref{thm:main-words}]
Duplicating $c_0$ twice yields $B \colon \{0, 1\}^4 \times \{0, 1\}^4 \to \{0, 1\}$ with $\Ca(B) = 4$, $\Covzero(B) = 9$, and $\Covone(B) = 8$. Running $\Pi_4$ coordinatewise gives $\Ca(B^{\times n}) \le 4n$, while Lemma~\ref{lem:kronecker-cov}(1),(3) gives $\Cov(B^{\times n}) = \sum_{w \in \{0, 1\}^n} 9^{|w|_0} 8^{|w|_1} = 17^n$, hence $\CCND(B^{\times n}) \ge \lceil n \log_2 17 \rceil$ and $\Rzero(B^{\times n}) \ge n \log_2 17$.
\end{proof}

\section{Dual-Polarity Kronecker Lifting: Proof of Theorems~\ref{thm:main-predicate} and~\ref{thm:general-lifting}}\label{sec:lifting}

We now show how to convert \emph{any} total multi-output function $U \colon \mathcal{X} \times \mathcal{Y} \to \Sigma$ with $\Cov(U) > 2^{\Ca(U)}$ directly into a family of single-bit total Boolean predicates on binary strings of length $n$ achieving an $\Omega(n)$ separation in $n$, without any exponential tree blowup.

\begin{construction}[Diagonal-target and dual-polarity predicates]\label{constr:dual-polarity}
Let $U \colon \mathcal{X} \times \mathcal{Y} \to \Sigma$ be any total function on finite sets. Define its \emph{diagonal-target Boolean predicate} $P_U \colon (\Sigma \times \mathcal{X}) \times (\Sigma \times \mathcal{Y}) \to \{0, 1\}$ by
\begin{equation}\label{eq:pu-def}
  P_U\bigl((\tau, x),\, (\tau', y)\bigr) \;:=\; \1\bigl[\tau = \tau' = U(x, y)\bigr].
\end{equation}
Specializing~\eqref{eq:pu-def} to the padded $4$-round Boolean predicate $B \colon \{0, 1\}^4 \times \{0, 1\}^4 \to \{0, 1\}$ ($\Sigma = \{0, 1\}$) gives the $5$-bit \emph{dual-polarity gadget} $F_5 := P_B \colon \{0, 1\}^5 \times \{0, 1\}^5 \to \{0, 1\}$, whose $32 \times 32$ truth-table matrix (ordered by $\tau = 0, 1$ and $\tau' = 0, 1$) is the block-diagonal direct sum
\begin{equation}\label{eq:f5-matrix}
  F_5 \;=\; \begin{pmatrix} \overline{B} & \mathbf{0}_{16\times 16} \\ \mathbf{0}_{16\times 16} & B \end{pmatrix} \;=\; \overline{B} \oplus B.
\end{equation}
For every $m \ge 1$, the $m$-fold Kronecker power $P_U^{\otimes m} \colon (\Sigma \times \mathcal{X})^m \times (\Sigma \times \mathcal{Y})^m \to \{0, 1\}$ computes the conjunction
\[
  P_U^{\otimes m}\bigl((\vec{\tau}, \vec{x}),\, (\vec{\tau}', \vec{y})\bigr) \;=\; \bigwedge_{q=1}^m \1\bigl[\tau_q = \tau'_q = U(x_q, y_q)\bigr] \;=\; \1\Bigl[\vec{\tau} = \vec{\tau}' = U^{\times m}(\vec{x}, \vec{y})\Bigr],
\]
and for $U = B$ this coincides with $F_{5m} = F_5^{\otimes m} \colon \{0, 1\}^{5m} \times \{0, 1\}^{5m} \to \{0, 1\}$ in~\eqref{eq:fn-intro}.
\end{construction}

\begin{proof}[Proof of Theorems~\ref{thm:main-predicate} and~\ref{thm:general-lifting}]
Let $(T_A, T_B)$ be an adversarial half-duplex protocol of depth $h = \Ca(U)$ computing $U \colon \mathcal{X} \times \mathcal{Y} \to \Sigma$ (for $U = B$, $h = 4$).

\textbf{1. Adversarial half-duplex upper bound $\Ca(P_U^{\otimes m}) \le hm + 2$.}
We construct half-duplex protocol trees $(T_A^{(m)}, T_B^{(m)})$ of depth $hm + 2$ computing $P_U^{\otimes m}((\vec{\tau}, \vec{x}), (\vec{\tau}', \vec{y}))$ against every malicious adversary:
\begin{itemize}
  \item \textbf{Stages $q = 1, \dots, m$ (at most $hm$ rounds):} Ignoring $\vec{\tau}$ and $\vec{\tau}'$, Alice and Bob sequentially execute $(T_A, T_B)$ on $(x_q, y_q) \in \mathcal{X} \times \mathcal{Y}$ for $q = 1, \dots, m$ (attaching copies of Stage~$q+1$ at each leaf of Stage~$q$ labeled by $\sigma_q \in \Sigma$). Because $(T_A, T_B)$ computes the total function $U$ under Definition~\ref{def:hd-protocol}, against \emph{every} sequence of adversarial choices $(i, j) \in \{0, 1\}^2$ in silent rounds, at the end of Stage~$q$ both tokens simultaneously enter the subtree indexed by the exact same symbol $\sigma_q = U(x_q, y_q) \in \Sigma$. Thus, after Stage~$m$ (at depth $\le hm$; for $U = B$, at uniform depth $4m$), both players simultaneously know the entire vector $\vec{\sigma} = (\sigma_1, \dots, \sigma_m) = U^{\times m}(\vec{x}, \vec{y}) \in \Sigma^m$.
  \item \textbf{Penultimate round (classical):} At the node indexed by $\vec{\sigma}$, Alice evaluates the single bit $a := \1[\vec{\tau} = \vec{\sigma}] \in \{0, 1\}$ locally and executes $\mathrm{send}(a)$, while Bob executes $\mathrm{receive}$ and deterministically learns $a$.
  \item \textbf{Final round (classical):} At the node indexed by $(\vec{\sigma}, a)$, Bob evaluates $b := \1[\vec{\tau}' = \vec{\sigma}] \in \{0, 1\}$, sets $z := a \wedge b \in \{0, 1\}$, and executes $\mathrm{send}(z)$, while Alice executes $\mathrm{receive}$. Both tokens simultaneously reach leaves labeled by $z = \1[\vec{\tau} = \vec{\sigma}] \wedge \1[\vec{\tau}' = \vec{\sigma}] = P_U^{\otimes m}((\vec{\tau}, \vec{x}), (\vec{\tau}', \vec{y}))$.
\end{itemize}
Hence $\Ca(P_U^{\otimes m}) \le hm + 2$. In particular, for $F_n$ ($n \ge 5$, $m = \lfloor n/5 \rfloor$), ignoring the trailing $n - 5m \in \{0,\dots,4\}$ bits gives $\Ca(F_n) = \Ca(F_{5m}) \le 4m + 2 \le \frac{4}{5}\,n + 2$.

\textbf{2. Fractional $1$-covering, non-deterministic, and Las Vegas lower bounds.}
Ordered by $\tau, \tau' \in \Sigma$, the matrix of $P_U$ is the block-diagonal direct sum $P_U = \bigoplus_{\tau \in \Sigma} I_\tau(U)$ with identically zero off-diagonal blocks ($\tau \neq \tau'$). By Lemma~\ref{lem:kronecker-cov}(2) and~(1),
\[
  \Covone(P_U) = \sum_{\tau \in \Sigma} \Covone\bigl(I_\tau(U)\bigr) = \Cov(U), \qquad
  \Covone\bigl(P_U^{\otimes m}\bigr) = \Cov(U)^m.
\]
For $U = B$, Theorem~\ref{thm:main-base} gives $\Covone(F_5) = \Covzero(B) + \Covone(B) = 9 + 8 = 17$ (and $\Ccov_1(F_5) = 10 + 8 = 18$), whence $\Covone(F_n) = \Covone(F_{5m}) = 17^m$. Applying $\CC(F_n) \ge \CCND(F_n) \ge \CConeND(F_n) \ge \lceil \log_2 \Covone(F_n)\rceil$ and Lemma~\ref{lem:kronecker-cov}(3) yields $\CConeND(F_n) \ge \lceil m \log_2 17 \rceil$ and $\Rzero(F_n) \ge m \log_2 17$. Since $F_n$ is total, \cite[Lemmas~2 and~3]{DV25} give $\CCloc(F_n) = \CC(F_n)$ and $\Caloc(F_n) = \Ca(F_n)$, proving all claims of Theorem~\ref{thm:main-predicate} (note that leaving a single input pair of $F_n$ undefined preserves the exact same $\Omega(n)$ local gap on a strictly partial Boolean predicate).

\textbf{3. Supremum identity~\eqref{eq:sup-equality}.}
For every predicate $F \colon \{0, 1\}^n \times \{0, 1\}^n \to \{0, 1\}$, trivially $\Covone(F) \le \Cov(F)$, so the three suprema $S_1 \le S_2 \le S_3$ in~\eqref{eq:sup-equality} are ordered upward. Conversely, for any $U \colon \mathcal{X} \times \mathcal{Y} \to \Sigma$ and $m \ge 1$, set $n_m := \lceil \log_2 \max(|\Sigma\times\mathcal{X}|^m, |\Sigma\times\mathcal{Y}|^m)\rceil$ and pad $P_U^{\otimes m}$ with all-zero rows and columns (assigning padded inputs the same protocol actions as an arbitrary valid input, except outputting $0$ in the final two classical rounds) to obtain $\widehat{F}_{n_m} \colon \{0, 1\}^{n_m} \times \{0, 1\}^{n_m} \to \{0, 1\}$ with $\Covone(\widehat{F}_{n_m}) = \Cov(U)^m$ and $\Ca(\widehat{F}_{n_m}) \le m\,\Ca(U) + 2$. Letting $m \to \infty$ gives $S_1 \ge \lim_{m\to\infty} \frac{m \log_2 \Cov(U)}{m\,\Ca(U) + 2} = \frac{\log_2 \Cov(U)}{\Ca(U)}$, whence $S_1 = S_2 = S_3$.
\end{proof}

\begin{remark}[Concrete finite-$n$ thresholds]\label{rem:finite-thresholds}
Already at $n = 4$, the base predicate $B \colon \{0, 1\}^4 \times \{0, 1\}^4 \to \{0, 1\}$ satisfies $\Ca(B) = 4 < 5 = \CCND(B) = \CC(B)$. For pure Kronecker powers $F_{5m}$ ($n = 5m$), the strict $1$-non-deterministic separation $\CConeND(F_{5m}) > \Ca(F_{5m})$ holds from $m = 23$ ($n = 115$ bits: $\Ca \le 94 < 95 \le \CConeND$), reaches gap $\ge 2$ at $m = 35$ ($n = 175$: $142$ vs.\ $144$), and gap $\ge 3$ at $m = 46$ ($n = 230$: $186$ vs.\ $189$).
\end{remark}

\section{Structural Barriers and Open Problems}\label{sec:barriers}

We record two short barrier propositions clarifying why $\Cov(f) > 2^{\Ca(f)}$ and private polarity inputs in $F_{5m}$ are both essential, and highlight the main open problems that remain.

\begin{proposition}[Lov\'asz--Stein ceiling when $\Cov(f) \le 2^h$]\label{prop:lovasz-stein-barrier}
Let $f \colon \mathcal{X} \times \mathcal{Y} \to \mathcal{Z}$ be any total function with $\Ca(f) \le h$ and $\Cov(f) \le 2^h$ (such as the $5$-round function $M$ of~\cite{DV25}, where $h = 5$ and $\Cov(M) \le C^D(M) = 30 < 32$). Then for all $n \ge 1$,
\[
  \CCND(f^{\times n}) \;\le\; \Bigl\lceil n \log_2 \Cov(f) + \log_2\bigl(1 + n \ln(|\mathcal{X}|\cdot|\mathcal{Y}|)\bigr)\Bigr\rceil \;\le\; hn + O(\log n).
\]
In particular, for the function $M$ of~\cite{DV25} ($29 \times 15$, $\Cov(M) \le 30$), $\CCND(M^{\times n}) < 5n$ for all $n \ge 100$.
\end{proposition}

\begin{proof}
By Lemma~\ref{lem:kronecker-cov}(1), $\Cov(f^{\times n}) = \Cov(f)^n$. Applying the Lov\'asz--Stein rounding theorem~\cite{Lov75} to the monochromatic-rectangle hypergraph on $|\mathcal{X}|^n |\mathcal{Y}|^n$ vertices yields $\Ccov(f^{\times n}) \le (1 + n \ln(|\mathcal{X}|\cdot|\mathcal{Y}|))\,\Cov(f)^n$, and taking $\lceil \log_2(\cdot)\rceil$ gives the bound ($100\log_2 30 + \log_2(1 + 100\ln 435) \approx 499.94 < 500$ at $n = 100$).
\end{proof}

\begin{proposition}[Collapse of fixed-outer-function compositions vs.\ dual-polarity lifting]\label{prop:nonadaptive-collapse}
For any total function $U \colon \mathcal{X} \times \mathcal{Y} \to \Sigma$ and any \emph{fixed} outer Boolean function $H \colon \Sigma^m \to \{0, 1\}$, the composition $(H \circ U^{\times m})(\vec{x}, \vec{y}) := H(U(x_1, y_1), \dots, U(x_m, y_m))$ satisfies
\[
  \CC\bigl(H \circ U^{\times m}\bigr) \;\le\; \min\Bigl\{\bigl\lceil m \log_2 |\mathcal{X}| \bigr\rceil,\; \bigl\lceil m \log_2 |\mathcal{Y}| \bigr\rceil\Bigr\} + 1.
\]
In particular, $\CC(H \circ B_{16\times 14}^{\times m}) \le \lceil m \log_2 14 \rceil + 1 \approx 3.8074\,m + 1 < 4m$ for all $m \ge 6$.
\end{proposition}

\begin{proof}
If $|\mathcal{Y}| \le |\mathcal{X}|$, Bob sends $\vec{y} \in \mathcal{Y}^m$ to Alice in $\lceil m \log_2 |\mathcal{Y}| \rceil$ bits, and Alice returns $H(U^{\times m}(\vec{x}, \vec{y}))$ in $1$ bit.
\end{proof}

\begin{remark}[Why $F_{5m}$ defeats Proposition~\ref{prop:nonadaptive-collapse}]
While $F_{5m} = \AND_m \circ F_5^{\times m}$ is itself a non-adaptive conjunction, its base gadget is not $B_{16\times 14}$ ($16 \times 14$), but $F_5 = \overline{B} \oplus B$, whose reduced size is $32 \times 28$. Adding the $1$-bit private polarity targets $\tau_q, \tau'_q \in \{0, 1\}$ doubles Bob's reduced per-coordinate column count from $14 < 16$ to $28 > 17 > 16$, raising the trivial input-dumping cost to $\lceil m \log_2 28\rceil + 1 \approx 4.8074\,m + 1 \gg 4m + 2$, whereas the half-duplex protocol never transmits $\tau_q, \tau'_q$ coordinatewise: it learns $\vec{\sigma} = B^{\times m}(\vec{x}, \vec{y})$ first in $4m$ rounds and compresses all $2m$ private polarity checks into just $2$ global bits at the end.
\end{remark}

\paragraph{Open problems.}
\begin{enumerate}
  \item \textbf{Exact asymptotic ratio.} Combining Theorems~\ref{thm:main-predicate} and~\ref{thm:general-lifting} with~\cite{HIMS18} and Lemma~\ref{lem:universal-five-halves} yields
  \[
  \begin{aligned}
    1.021866 \;\approx\; \frac{\log_2 17}{4} &\;\le\; \sup_{F \colon \{0,1\}^n\times\{0,1\}^n\to\{0,1\}} \frac{\CC(F)}{\Ca(F)} \;\le\; 2,\\
    \frac{\log_2 17}{4} &\;\le\; \sup_{F \colon \{0,1\}^n\times\{0,1\}^n\to\{0,1\}} \frac{\log_2 \Cov(F)}{\Ca(F)} \;\le\; \log_2 \frac{5}{2} \;\approx\; 1.321928.
  \end{aligned}
  \]
  Determining the exact constants---in particular, via protocols of depth $h \ge 5$ with multiple half-duplex rounds---remains open.
  \item \textbf{Depth-$3$ threshold.} Does $\CC(f) = \Ca(f)$ hold for \emph{all} total functions with $\Ca(f) \le 3$?
  \item \textbf{Bounded-error randomized complexity.} Does two-sided bounded-error classical randomized complexity $R_{1/3}(F_n)$ (or of a modified predicate) also exceed $\Ca$ asymptotically?
\end{enumerate}

{\emergencystretch=5em

}


\begin{thebibliography}{99}

\bibitem{Dek26}
M.~Dektiarev,
``Tight half-duplex communication bounds with adversary'',
arXiv preprint \href{https://arxiv.org/abs/2612.04697}{arXiv:2612.04697 [cs.CC]}, December 2026.

\bibitem{DV25}
N.\,K.~Vereshchagin, M.\,V.~Dektiarev,
``Half-duplex communication complexity with adversary can be less than the classical communication complexity'',
\emph{Sbornik: Mathematics}, \textbf{216}:6 (2025), 742--779,
\href{https://doi.org/10.4213/sm10159e}{doi:10.4213/sm10159e}
(Russian original: \emph{Matematicheskii Sbornik}, \textbf{216}:6 (2025), 3--45;
preprint: \href{https://arxiv.org/abs/2405.16881}{arXiv:2405.16881 [cs.CC]}).

\bibitem{HIMS18}
K.~Hoover, R.~Impagliazzo, I.~Mihajlin, A.\,V.~Smal,
``Half-duplex communication complexity'',
\emph{29th International Symposium on Algorithms and Computation (ISAAC 2018)},
LIPIcs, vol.~123, Schloss Dagstuhl -- Leibniz-Zentrum f\"ur Informatik, 2018, pp.~10:1--10:12,
\href{https://doi.org/10.4230/LIPIcs.ISAAC.2018.10}{doi:10.4230/LIPIcs.ISAAC.2018.10};
revised full version: \emph{ECCC}, Report TR18-089 (Rev.~6), 2021,
\href{https://eccc.weizmann.ac.il/report/2018/089/}{eccc.weizmann.ac.il/report/2018/089}.

\bibitem{KKN95}
M.~Karchmer, E.~Kushilevitz, N.~Nisan,
``Fractional covers and communication complexity'',
\emph{SIAM J.\ Discrete Math.}, \textbf{8}:1 (1995), 76--92,
\href{https://doi.org/10.1137/S0895480192238482}{doi:10.1137/S0895480192238482}.

\bibitem{Kup26}
T.~Kuptsov,
``Rank bounds for half-duplex communication and a linear separation of adversaries'',
arXiv preprint \href{https://arxiv.org/abs/2611.36181}{arXiv:2611.36181 [cs.CC]}, November 2026.

\bibitem{KupIPmal}
T.~Kuptsov,
``Partition-rank bounds for adversarial half-duplex communication and the complexity of inner product'',
Preprint, Lomonosov Moscow State University, December 2026.

\bibitem{KRW95}
M.~Karchmer, R.~Raz, A.~Wigderson,
``Super-logarithmic depth lower bounds via the direct sum in communication complexity'',
\emph{Computational Complexity}, \textbf{5}:3--4 (1995), 191--204,
\href{https://doi.org/10.1007/BF01206317}{doi:10.1007/BF01206317}.

\bibitem{KW88}
M.~Karchmer, A.~Wigderson,
``Monotone circuits for connectivity require super-logarithmic depth'',
\emph{Proceedings of the 20th Annual ACM Symposium on Theory of Computing (STOC 1988)},
ACM, New York, 1988, pp.~539--550,
\href{https://doi.org/10.1145/62212.62265}{doi:10.1145/62212.62265}.

\bibitem{KN97}
E.~Kushilevitz, N.~Nisan,
\emph{Communication Complexity},
Cambridge University Press, Cambridge, 1997.

\bibitem{Lov75}
L.~Lov\'asz,
``On the ratio of optimal integral and fractional covers'',
\emph{Discrete Mathematics}, \textbf{13}:4 (1975), 383--390,
\href{https://doi.org/10.1016/0012-365X(75)90059-X}{doi:10.1016/0012-365X(75)90059-X}.

\bibitem{Meir20}
O.~Meir,
``Toward better depth lower bounds: two results on the multiplexor relation'',
\emph{Computational Complexity}, \textbf{29}:4 (2020), Art.~4,
\href{https://doi.org/10.1007/s00037-020-00194-8}{doi:10.1007/s00037-020-00194-8}.

\bibitem{SmalThesis}
A.\,V.~Smal,
\emph{Proofs of Lower Bounds on the Size of Formulas for Boolean Functions Using Communication Complexity},
Ph.D.\ thesis, St.\ Petersburg Department of V.\,A.~Steklov Institute of Mathematics of RAS, 2022.

\bibitem{Yao79}
A.\,C.-C.~Yao,
``Some complexity questions related to distributive computing'',
\emph{Proceedings of the 11th Annual ACM Symposium on Theory of Computing (STOC 1979)},
ACM, New York, 1979, pp.~209--213,
\href{https://doi.org/10.1145/800135.804414}{doi:10.1145/800135.804414}.

\end{thebibliography}
\end{document}